\documentclass{relaxed_system_lab}

\usepackage[T1]{fontenc}
\usepackage{charter}
\usepackage{amsmath,amssymb}
\usepackage{algorithm}
\usepackage{algorithmic}
\usepackage{array}
\usepackage{enumitem}
\usepackage{xspace}
\setlist[itemize]{topsep=2pt,itemsep=1pt,parsep=0pt,partopsep=0pt,leftmargin=1em}

\newcommand{\sysname}{\textsc{VISTA}\xspace}
\definecolor{answerfill}{RGB}{233,240,252}
\definecolor{answerframe}{RGB}{35,55,190}
\newtcolorbox{answerbox}{enhanced,breakable=false,colback=answerfill,colframe=answerframe,boxrule=1.1pt,arc=3.5mm,left=3mm,right=3mm,top=1.6mm,bottom=1.6mm,before skip=5pt,after skip=5pt,fontupper=\itshape\small}

\title{\sysname: Verifiable Index Synthesis for Trusted ANN}
\author[1,*]{Zipeng Qiu}
\author[1,*]{Chenyue Li}
\author[1]{Fengmei Jin}
\author[1,\dagger]{Binhang Yuan}
\affiliation[1]{HKUST, Hong Kong, China}
\contribution[*]{Equal contribution}
\contribution[\dagger]{Corresponding author}

\DeclareRobustCommand{\authoremails}{%
  \email{zqiuao@connect.ust.hk}, \email{clieh@connect.ust.hk},
  \email{fmjin@ust.hk}, \email{biyuan@ust.hk}}
\DeclareRobustCommand{\artifacturl}{\url{https://github.com/TabibitoQZP/zkRPF}}
\checkdata[Email]{\authoremails}
\checkdata[Artifact availability]{\artifacturl}
\hypersetup{
  pdftitle={VISTA: Verifiable Index Synthesis for Trusted ANN},
  pdfauthor={Zipeng Qiu, Chenyue Li, Fengmei Jin, Binhang Yuan}
}

\abstract{
Zero-knowledge (ZK) proofs can be used by a vector-search service to verify approximate nearest-neighbor (ANN) search over a committed index without revealing private vectors. However, these query proofs do not verify how the index was constructed: a provider can omit records and still pass every subsequent query proof. To address this gap, we present \sysname, \emph{Verifiable Index Synthesis for Trusted ANN}, which enables a client to verify that a random projection forest (RPF) was faithfully constructed from a committed raw database without accessing the data or rebuilding the index. Rather than verifying construction step by step, \sysname directly verifies the resulting index by organizing the RPF into fixed-capacity buckets: bucket proofs verify each record's splitting constraints, while order-independent record summaries verify that each tree holds exactly the committed records. For subsequent queries, \sysname reuses the resulting construction certificate to verify routing and candidate reranking, linking search results back to the committed database. On SIFT1M and GIST1M, our Plonky2 prototype keeps per-proof memory within server RAM, scales parallel proving by up to 6.8$\times$, and keeps query proofs under 10~MiB with 0.13--2.7~s verification. Routing via public PCA further lifts GIST recall, while folding its linear map into the record summary cuts construction proving work by up to 57\%.
}

\begin{document}
\maketitle

\section{Introduction}

\begin{figure*}[t]
    \centering
    \includegraphics[width=\linewidth]{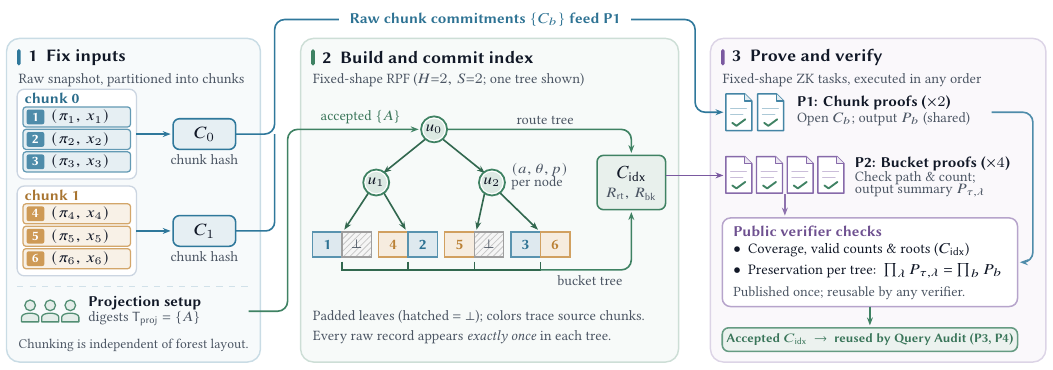}
    \caption{Overview of \sysname. Color-coded records (blue: chunk~0; orange: chunk~1) trace from raw chunks into padded buckets; one tree is shown. Accepted projection digests fix the directions used by the builder. Chunk and bucket proofs connect the two layouts through record-preservation and placement checks; accepted roots are reused by query audit.}
    \label{fig:intro-overview}
\end{figure*}

Dense retrieval over embedding vectors is a standard primitive for semantic search, recommendation, and retrieval-augmented generation~\cite{lewis2020retrieval,karpukhin2020dense}. At million-vector scale, providers serve queries through approximate nearest-neighbor (ANN) indexes such as IVF-PQ, HNSW, and random projection forests (RPFs)~\cite{jegou2010product,johnson2019billion,malkov2018efficient,dasgupta2008random}. When retrieval is outsourced to an untrusted service, clients need assurance that returned results reflect honest search rather than skipped, stale, or manipulated answers. Because the underlying corpus and embeddings are often proprietary or sensitive, they cannot simply be handed over to clients for auditing. Recent zero-knowledge (ZK) retrieval systems address query integrity by letting a provider prove that it executed the agreed search over a committed index without revealing private vectors~\cite{qiu2026v3db,jiang2026zkrag,lin2026verirag,avramov2026atlas}. Their guarantee, however, is strictly \emph{index-relative}: it certifies the search, not the index.

This leaves a gap, i.e., was the committed index itself built from the promised raw data? Consider a company that publishes a private archive of product reports and serves an ANN index over it. A user investigating a recurring fault relies on every released report being searchable. If the provider silently drops failure reports during indexing, builds the new index from a stale snapshot, or biases how records are partitioned, every subsequent query proof still verifies. We therefore study the \emph{construction-audit problem}: given a committed raw database snapshot, public construction rules, and a published ANN index, prove that the index was built faithfully from that snapshot against a malicious provider that may drop, substitute, duplicate, or misplace records.

Solving this problem yields a publicly verifiable construction certificate, produced once per index version and reusable by any subsequent client or auditor without exposing private data or requiring anyone to rebuild the index. Once the index is certified, the service can answer ordinary queries without generating proofs, while allowing clients to request query verification on demand against the certified index. This accountability matters most when dense retrieval informs high-stakes decisions over proprietary corpora, such as patent, news, and legal search~\cite{questel_sophia_search,clarivate_derwent_ai_search,factiva_news_search_api,lexis_api}.

Auditing construction is fundamentally harder than auditing a query because construction has no locality. A query touches only a small set of clusters, graph nodes, or candidates, keeping its proof small. Index construction must account for all $N$ records of dimension $D$ ($ND$ private values). Proving the entire build in one monolithic circuit is infeasible because ZK memory scales with circuit size: extrapolating our measurements, a single proof over $2^{20}$ GIST records requires tens of terabytes, far exceeding a 944~GiB server (Section~\ref{subsec:memory_extrapolation}). Yet splitting construction into small independent tasks is insufficient alone, because locally valid partitions can still omit or repeat records without a global coverage check.

Mainstream ANN structures also resist fixed-shape decomposition. HNSW construction depends on sequential insertion history~\cite{malkov2018efficient}, while IVF-PQ relies on global model training before assigning records~\cite{jegou2010product,johnson2019billion}; proving either builder step by step entails tracing long, data-dependent states. Existing verifiable retrieval systems therefore place construction outside their proof boundary: authenticated-index methods return verification objects tied to an already trusted root~\cite{wang2024verifiable,cui2023towards,lu2024annproof}, and recent ZK-ANN systems certify search only after the index is committed~\cite{qiu2026v3db,jiang2026zkrag,lin2026verirag,avramov2026atlas}. To our knowledge, no prior system audits million-vector ANN index construction relative to a committed raw snapshot.

We present \sysname, \emph{Verifiable Index Synthesis for Trusted ANN}, which audits the \emph{finished index} rather than the builder's execution trace. Unlike HNSW and IVF-PQ, an RPF needs neither insertion-order history nor data-dependent global training: each internal node splits its records by comparing projections along a fixed public random direction~\cite{rabin1983transaction,syta2017scalable} against a local threshold. Much like checking a database partition without re-running the sort, \sysname organizes the RPF into fixed-depth trees with equal-capacity leaf buckets and directly verifies two properties on the finished buckets: \emph{placement} (every record in a bucket satisfies the split conditions along its root-to-leaf path) and \emph{preservation} (across each tree, the union of all buckets matches the committed raw database). Combined with balanced left/right counts at every split and deterministic tie-breaking by unique record ID, these two checks uniquely determine which records belong in each bucket, eliminating any need to prove how the builder sorted the data.

To turn this formulation into memory-bounded, parallelizable proofs, \sysname decouples snapshot verification from tree verification into fixed-size tasks (Figure~\ref{fig:intro-overview}). On the data side, the committed raw database is divided into fixed-size chunks, each summarized once into an order-independent fingerprint that is reused across all trees in the forest. On the index side, each leaf bucket is verified independently by a fixed-shape circuit that checks its path placement and contributes a matching bucket fingerprint; combining chunk and bucket fingerprints across a tree confirms global preservation without loading the full dataset into one circuit. The resulting committed tree roots then anchor on-demand query proofs for routing and candidate reranking.

We implement \sysname in Plonky2 and evaluate it on million-vector SIFT1M and GIST1M benchmarks. Task decomposition keeps per-proof memory within commodity server RAM and scales parallel proving by up to 6.8$\times$ under a fixed CPU budget. While full-forest proving remains an offline, once-per-version job, an independent verifier checked our complete eight-tree SIFT1M construction certificate in 20.27\,s and verified ten audited queries in 0.13\,s on average (with query audits on raw vectors staying under 10\,MiB and one second across all evaluated shapes). We also study how forest shape, proof packaging, and PCA routing trade accuracy against cost, showing that PCA routing lifts high-dimensional recall while folding its public linear map into the chunk summary cuts construction proving work by up to 57\%.

In summary, we make three key contributions:
\begin{itemize}
    \item \textbf{Audit-by-final-partition formulation.} We show that checking finished leaf buckets via local placement, balanced counts, and snapshot preservation certifies an RPF with fixed-size tasks, without proving step-by-step sorting.
    \item \textbf{End-to-end verifiable RPF design and implementation.} We design and implement four fixed-shape Plonky2 circuits linking raw-data chunks, committed index roots, and audited top-$k$ queries under one accepted index version.
    \item \textbf{Systematic empirical evaluation.} We evaluate retrieval accuracy, memory bounds, fixed-core parallel proof serving, and PCA routing trade-offs on SIFT1M and GIST1M.
\end{itemize}

\section{Preliminaries and Related Work}
\label{sec:preliminaries}
\label{sec:related_work}

\subsection{ZK Proofs}
\label{subsec:prelim-zk-plonky2}

A ZK proof certifies a public claim without revealing private witnesses~\cite{goldwasser1985knowledge}. \sysname builds directly on three standard ZK primitives without modifying Plonky2: commit-then-prove to bind private data, multiset fingerprints to equate reordered layouts, and parallel/batched proving to scale to million-record indexes.

\noindent\textbf{Algebraic constraints and commit-then-prove.}
To make a claim checkable, ZK systems express it as \emph{algebraic constraints} over a finite field \(\mathbb F\)~\cite{groth16,plonk}.
Consider \texttt{SELECT x FROM T WHERE i = b} over private rows \((0,x_0),(1,x_1)\), with public selector \(b\) and result \(y\).
Without binding the table beforehand, a prover could invent arbitrary rows producing \(y\).
Publishing a hash commitment \(h=\mathsf H(x_0,x_1)\) before the query and checking both selection and commitment inside the proof gives:
\[
  b(b-1)=0,\qquad y=(1-b)x_0+b x_1,\qquad h=\mathsf H(x_0,x_1).
\]
Unlike a conventional program that branches dynamically or loops over variable-length lists at runtime, a ZK circuit must unroll all branches and loop bounds statically at compile time: both rows appear in the same constraint pattern (a reusable \emph{gadget}), with \(b\) selecting their contribution. This fixed structure is why regular record layouts matter for database proofs. For large tables, a Merkle tree applies the same commit-then-prove pattern by checking a private authentication path from the selected record up to the committed Merkle root~\cite{merkle1987digital}.

\noindent\textbf{Multiset fingerprints and Fiat--Shamir challenges.}
Binding chunks and buckets alone is insufficient: construction auditing must also check that these two differently ordered layouts hold the exact same records without sorting them in-circuit. ZK protocols use \emph{multiplicative fingerprints}: each record \(r\) maps to a linear factor \(\Phi_{\alpha,\beta}(r)\) evaluated at random challenges \((\alpha,\beta)\), so by commutativity of multiplication, \(\prod_r \Phi_{\alpha,\beta}(r)\) is order-independent. Because distinct record sets define different polynomials in \((\alpha,\beta)\), they collide at a random challenge only with negligible probability. To keep verification non-interactive and public, the prover commits to both layouts first and then derives \((\alpha,\beta)\) by hashing all public commitments (Fiat--Shamir), letting any verifier recompute the challenges and check that the layout products match.

\noindent\textbf{Parallel and batched proofs.}
Once construction splits into uniform chunk and bucket circuits, prover memory and throughput become the bottleneck. Each fixed \emph{circuit} compiles once for reuse; in Plonky2, gates pad to a power-of-two domain \(M\), with memory scaling as \(O(M)\) and proving time as \(O(M\log M)\). \sysname uses standard execution levers directly---parallel workers across tasks for core utilization, and batching \(B\) tasks per proof to shrink certificate size and verification time---and evaluates both separately.

\subsection{Random Projection Forests}
\label{subsec:prelim-ann}
\label{subsec:prelim-rpf}

\begin{figure}[t]
\centering
\includegraphics[width=\columnwidth]{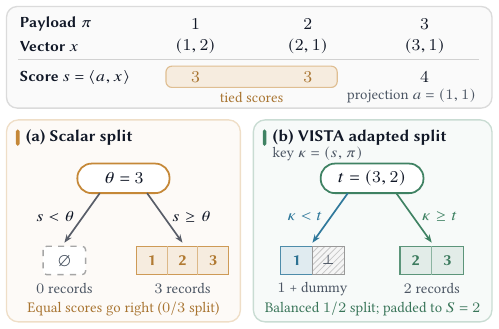}
\caption{The same records under two split rules. (a) Scalar median with equal scores routed right: \(0/3\) records. (b) Lexicographic pivot \((3,2)\): \(1/2\) records, padded to \(S=2\). Panel (a) illustrates this tie convention, not all RPF implementations.}
\label{fig:prelim-rpf-tiebreak}
\end{figure}

A vector database stores records as payload/vector pairs \((\pi_i,x_i)\), where \(x_i\) is the encoded vector used for distance computation and \(\pi_i\in\mathbb F\) is a unique integer record ID (encoded as a field element).
Throughout this paper, we assume that payloads are \emph{unique}, i.e., \(\pi_i\ne\pi_j\) for \(i\ne j\).
An ANN index uses the query \(q\) to retrieve a smaller candidate set and then reranks those candidates by the target distance, returning ranked payloads rather than exposing the private vectors~\cite{gionis1999similarity,malkov2018efficient,johnson2019billion}.
A proof over such an index is therefore algorithm-relative: it certifies faithful execution of the specified approximate search, not global exact nearest-neighbor optimality.

\noindent\textbf{Random projection forests.}
A random projection tree recursively partitions a vector set by choosing a projection vector \(a\) at each internal node and comparing the score \(\langle a,x_i\rangle\) with a threshold \(\theta\)~\cite{dasgupta2008random,dhesi2010random}.
Records with scores below the threshold go to the left child, while records with scores at or above the threshold go to the right child under a fixed tie-breaking rule.
A query follows the same comparisons from the root to one leaf, and a random projection forest repeats this process over multiple independently built trees; the union of the reached leaf buckets forms the candidate set that is reranked by the target distance.
Figure~\ref{fig:prelim-rpf-tiebreak} shows a one-node example.
With \(a=(1,1)\) and \(\theta=3\), the three records have scores \(3,3,\) and \(4\). Under the illustrated score-only convention, equality goes right, so all three enter the right child.

\noindent\textbf{From plain RPFs to a verifiable layout.}
Unlike IVF-PQ (which trains shared codebooks~\cite{jegou2010product,johnson2019billion}) and HNSW (which updates graph links sequentially during insertion~\cite{malkov2018efficient}), an RPF builds each tree top-down from independent random directions without global training or insertion-order dependence. Two properties of a plain RPF still conflict with fixed-shape circuits. First, the tree is data-dependent: leaf sizes vary, so bucket proofs would need data-dependent loop bounds. Second, a scalar threshold sends all records tied at the threshold to the same child; Figure~\ref{fig:prelim-rpf-tiebreak}(a) gives an empty left child and three records on the right.

\sysname therefore fixes the number of trees \(L\), the depth \(H\), and the hard capacity \(S\) of every leaf bucket so each bucket compiles into a uniform circuit. To make each split balanced, it orders records by the key \((\langle a,x_i\rangle,\pi_i)\) and chooses a separating boundary \((\theta,p)\) between the two halves. Unique payloads make this order strict even when projection scores tie. In Figure~\ref{fig:prelim-rpf-tiebreak}(b), the boundary \((3,2)\) sends payload \(1\) left and payloads \(2,3\) right, and the smaller side is padded with a canonical dummy record. This sacrifices adaptivity for regular loops, a uniform memory layout, a fixed candidate budget \(L\cdot S\), and identical proof tasks. The same record can fall in the leaves of several trees, and leaves may hold padding, so \(LS\) counts candidate slots, not distinct candidates. Akin to subspace-based ANN methods~\cite{abdullah2014spectral}, an optional extension applies one public PCA map~\cite{pearson1901liii,abdi2010principal} for routing while reranking in the original space (Section~\ref{subsec:reduced_routing_extension}).

\subsection{Related Work}
\label{subsec:related_work}

\begin{table}[tb]
\centering\small
\caption{Closest approaches to auditing ANN retrieval and their support for construction audit.}
\label{tab:related}
\setlength{\tabcolsep}{3pt}
\begin{tabular}{@{}>{\raggedright\arraybackslash}p{0.31\columnwidth}>{\raggedright\arraybackslash}p{0.64\columnwidth}@{}}
\toprule
Approach & Support for construction audit\\
\midrule
VO-based ANN & Assumes a correctly set-up root; VO schemes often leak access metadata\\
Verifiable/ZK SQL & No ANN-specific ordering or high-dimensional vector support\\
TEE retrieval & Depends on hardware trust and attestation\\
ZK query proofs (ANN) & Start after construction; certify search over a given index\\
\textbf{\sysname} & ZK proof that the index follows the committed raw database\\
\bottomrule
\end{tabular}
\end{table}

Prior verifiable retrieval and authenticated-structure systems either trust the index root, certify search only after construction, or target single-tree indexes; none links a committed raw snapshot to a reusable multi-tree ANN certificate (Table~\ref{tab:related}).

\noindent\textbf{Verifiable query processing and retrieval integrity.}
Authenticated index methods return verification objects (VOs) tied to a signed structure~\cite{wang2024verifiable,cui2023towards,lu2024annproof} (e.g., ANNProof~\cite{lu2024annproof} over HNSW), which often leak access metadata without obfuscation~\cite{cui2023towards} and assume a trusted root. Verifiable/ZK SQL systems---vSQL~\cite{vsql}, zkSQL~\cite{li2023zksql}, and PoneglyphDB~\cite{gu2025poneglyphdb}---certify relational operators rather than ANN, while TEE-based retrieval~\cite{costan2016intel,sabt2015trusted} relies on hardware trust and attestation.

\noindent\textbf{ZK proofs for vector search.}
Recent ZK-ANN systems certify search \emph{relative to an already committed index}: V3DB~\cite{qiu2026v3db} audits IVF-PQ search on demand; zkRAG~\cite{jiang2026zkrag} proves HNSW traversal and priority queues; VeriRAG~\cite{lin2026verirag} covers RAG top-$k$ selection and chunking; and Atlas~\cite{avramov2026atlas} restructures HNSW traversal with graph-relative preprocessing. \sysname keeps V3DB's audit-on-demand model and certifies the upstream link from the agreed raw snapshot to the committed index so construction and query proofs compose. Whereas prior work proves \emph{search} traces over a fixed index, \sysname verifies finished partitions directly.

\noindent\textbf{Auditing data-structure construction.}
TAP~\cite{reijsbergen2023tap} uses ZK proofs to audit authenticated tree construction. \sysname targets ANN where each record enters multiple projection partitions, so its construction certificate must certify whole-snapshot coverage per tree, balanced root-to-leaf placement, and reusable routing commitments.

\section{System Overview}
\label{sec:overview}

We first outline the plaintext ANN workflow, then formalize the threat model and audit goals under an untrusted provider, and finally present \sysname's two-stage architecture.

\subsection{Outsourced ANN Setting and Plaintext Workflow}
\label{subsec:plaintext_workflow}

We consider an outsourced vector-search setting with three logical roles. The \emph{snapshot authority} releases a static, versioned snapshot---records pairing unique payloads with vectors---and public indexing parameters (forest shape, integer encoding, and an optional public PCA map). The \emph{provider} holds the private vectors, builds the ANN index offline per version, and answers online queries. The \emph{verifier} is a client or auditor that queries the index or checks public audit artifacts without receiving raw vectors. One party may play multiple roles (e.g., a data owner auditing an external host, or clients auditing a published archive).

Without zero-knowledge proofs, the plaintext workflow has two phases. In the \emph{offline indexing phase}, the provider builds an \(L\)-tree fixed-shape RPF over the released snapshot using the agreed projection directions (and optional PCA routing space), splitting each node into balanced halves and padding leaves to capacity \(S\) (Section~\ref{subsec:prelim-rpf}). In the \emph{online query phase}, given a query \(q\), the provider routes \(q\) to one leaf per tree, deduplicates the reached candidates by payload, reranks them by original-space squared Euclidean distance, and returns the top-\(k\) payloads while keeping all raw vectors private from clients.

\subsection{Threat Model and Audit Goals}
\label{subsec:threat_model}
\label{subsec:problem_formulation}

\noindent\textbf{Adversary.}
Because clients never see raw vectors or internal execution, a \emph{malicious provider} can cheat in either phase:
\begin{itemize}
    \item \textbf{Index-time tampering:} During construction, the provider may omit, substitute, or duplicate records, index a stale snapshot, or misplace records and bias splits so targeted items become unreachable. Once published, even honest search over such an index returns corrupted answers.
    \item \textbf{Serving-time tampering:} During search, the provider may route a query to the wrong leaf, answer from an uncertified index, drop candidates, or alter their distance-based ranking.
\end{itemize}

\noindent\textbf{Audit goals (contract).}
To close both attack surfaces without exposing raw vectors or rebuilding the index, auditing must enforce:
\begin{itemize}
    \item \textbf{Construction contract:} Every tree contains exactly the announced snapshot's records, each in its prescribed balanced partition under the accepted directions (and, under PCA routing, using features faithfully derived from the public PCA map).
    \item \textbf{Query contract:} Any audited query returns the payload order produced by faithful RPF routing and original-space reranking over that certified index's committed thresholds and buckets.
\end{itemize}
Across both contracts, private vectors, routing paths, and candidate distances must remain hidden from clients and auditors.

\noindent\textbf{Trust assumptions and scope.}
The verifier accepts the authority's announced snapshot version and public setup (indexing parameters, unbiased public-randomness directions, and any public PCA model) as its audit target; proofs constrain the provider's faithful use of those inputs. Snapshot completeness for the upstream application, statistical quality of random directions, PCA training soundness, and denial of service lie outside the guarantee. \sysname targets static versioned snapshots: updates create a new version requiring fresh certification.

\subsection{\sysname Architecture and Workflows}
\label{subsec:vista_overview}
\label{subsec:construction_workflow}
\label{subsec:query_workflow}

To enforce both contracts while leaving ordinary queries untouched, \sysname splits auditing into an offline, once-per-version \emph{construction audit} and an online, audit-on-demand \emph{query audit} across four fixed-shape proof relations (Section~\ref{sec:circuit_design}):
\begin{itemize}
    \item \textbf{P1 (chunk proof)} authenticates one raw-data chunk and outputs its record summary.
    \item \textbf{P2 (bucket proof)} checks one leaf bucket's placement and outputs its record summary.
    \item \textbf{P3 (route proof)} authenticates a query's path in one tree and computes bucket distances.
    \item \textbf{P4 (merge proof)} verifies the deduplicated, distance-ordered candidate list across trees.
\end{itemize}
P1 and P2 form the offline construction audit, yielding a reusable \emph{construction certificate} (accepted proofs and public checks) that P3 and P4 reuse on demand.

\noindent\textbf{Construction audit workflow.}
Figure~\ref{fig:intro-overview} shows its three stages:
\begin{itemize}
    \item \textbf{Stage 1 (fix inputs):} The authority splits the snapshot into disjoint fixed-size chunks with unique IDs and publishes chunk commitments \(\{C_b\}\) plus the projection setup \(\mathsf T_{\mathsf{proj}}\) fixing node directions via digests (from unbiased public randomness; Section~\ref{subsec:projection_setup}). Chunking is independent of forest layout.
    \item \textbf{Stage 2 (build and commit):} The provider builds the fixed-shape RPF and commits all routing parameters and padded buckets in \(C_{\mathsf{idx}}\) before audit challenges are derived, preventing challenge-adaptive tampering.
    \item \textbf{Stage 3 (prove and verify):} P1 opens each \(C_b\) in-circuit and outputs an order-independent multiplicative fingerprint (record summary) reused across all trees. P2 verifies each bucket's path constraints and valid count and outputs its summary over the slot witnesses in \(C_{\mathsf{idx}}\). The verifier checks complete chunk/bucket coverage, shared node parameters and roots, and per-tree product equality against the combined raw-chunk summary. Under public linear PCA routing, \sysname folds the map into the multiset challenge (Section~\ref{subsec:reduced_routing_extension}), certifying projected features without trusting the authority to preprocess them.
\end{itemize}

\noindent\textbf{On-demand query audit workflow.}
Once the certificate is accepted, ordinary queries run plaintext ANN search with zero proof overhead. When a client requests verification (a \emph{challenged} request), P3 proves each tree's route, opens the reached bucket against \(C_{\mathsf{idx}}\), and computes original-space distances; public candidate digests link P3 to P4, which certifies the fixed-length public payload list (distinct real candidates in nondecreasing distance order, followed by padding), from which the client reads the top-\(k\) ranked result payloads.

\noindent\textbf{Guarantee boundaries and public metadata.}
Subject to commitment binding, proof soundness, and the accepted setup, P1--P4 catch index-time and serving-time tampering whenever checked, and binding snapshot/index IDs blocks stale-version replay. Because balanced partitioning fixes leaf membership while allowing any threshold in the gap between adjacent keys, queries are defined relative to committed thresholds; \sysname does not guarantee identical routes across valid thresholds or exact nearest-neighbor optimality. The public statement includes dimensions, chunk/bucket labels, valid counts, commitments, projection digests, audit summaries, the query, and the full candidate payload order (plus the PCA map, centering vector, and reduced query when enabled); ZK protects private witnesses, not this public metadata or request timing.

\section{Verifiable RPF System}
\label{sec:circuit_design}

This section describes how \sysname realizes the construction and query audits as ZK circuits. The construction statement is the contract of Section~\ref{subsec:problem_formulation}: given the accepted raw-chunk commitments, the projection setup, and the index commitment \(C_{\mathsf{idx}}\), the provider shows that every tree holds exactly the committed records in their prescribed balanced partitions. The witnesses are the private records and routing parameters. We first compare three candidate audit units and explain why \sysname audits leaf buckets directly. We then fix the RPF semantics, define the four relations P1--P4, and finally describe how the resulting tasks are served.

\subsection{Choosing the Audit Unit}
\label{subsec:audit_unit}

The unit of proof determines both how large a single circuit is and what must be linked across circuits. Three choices are natural.

\noindent\textbf{One monolithic circuit.} The provider proves the entire build: hash all \(N_0\) records, then sort and split them at every node of every tree. This needs no linking, but the circuit holds \(N_0D\) private values at once, together with the comparisons that implement sorting. Its size grows with the database.

\noindent\textbf{Per-node build trace.} A natural decomposition follows the recursive tree-building algorithm one internal node at a time: each node's circuit scores its incoming records, sorts them, and splits them into left and right child arrays. This fails on two fronts. First, it still cannot bound peak circuit size, because the root node of every tree must ingest and sort all \(N_0\) records in a single circuit. Second, every parent node must commit to its two output arrays for the child circuits to read; since each of the \(H\) tree levels hands all \(N_0\) records down to the next level, \(L\) trees link \(O(LN_0H)\) intermediate record slots across circuits.

\noindent\textbf{Leaf buckets (\sysname).} Rather than prove intermediate sorting states, \sysname audits the completed leaf buckets directly: once the index is built, every record resides in a leaf bucket associated with a fixed root-to-leaf path. Each proof task checks one leaf bucket's records against every split predicate along its path, replacing the construction trace with shared commitments to node parameters and leaf buckets. Each bucket task takes \(S\) record vectors and \(H\) path-routing vectors (each of dimension \(D\)), giving \(O((S+H)D)\) vector inputs, and evaluates \(S\times H\) dot products of dimension \(D\), giving \(O(SHD)\) coordinate arithmetic for its path checks.

\begin{table}[tb]
\centering\small
\caption{Audit units for proving one index construction. \(N_0\) records, \(L\) trees of depth \(H\), bucket capacity \(S\), dimension \(D\). Projection costs \(O(LN_0HD)\) for the two build traces and \(O(LNHD)\) for leaf audits, where \(N=2^H S\) includes padding.}
\label{tab:audit_units}
\setlength{\tabcolsep}{3pt}
\begin{tabular}{@{}>{\raggedright\arraybackslash}p{0.29\columnwidth}>{\raggedright\arraybackslash}p{0.31\columnwidth}>{\raggedright\arraybackslash}p{0.35\columnwidth}@{}}
\toprule
Audit unit & Largest vector input & Linked across circuits\\
\midrule
Monolithic build & \(\Omega(N_0D)\) & none\\
Per-node build trace & \(\Omega(N_0D)\) at each root & \(O(LN_0H)\) record slots\\
Leaf buckets (\sysname) & \(O((S+H)D)\) & per-tree summaries, node hashes\\
\bottomrule
\end{tabular}
\end{table}

Table~\ref{tab:audit_units} summarizes the comparison: all three designs evaluate projections along each record's path, but the build traces must also sort intermediate records, whereas a leaf audit checks only the slots of one padded bucket. Since proof memory grows with circuit size (Section~\ref{subsec:memory_extrapolation}), the first two choices are bounded by the database size, whereas \sysname{}'s is bounded by leaf capacity, routing dimension, and tree depth. The tradeoff is a global obligation. Independently valid buckets could omit a raw record or repeat one that fits their paths, and a permutation of the complete database could preserve every record while putting them in incorrect buckets. \sysname therefore checks placement and preservation on the same slot witnesses. Balanced counts then fix the rank split at every node, so neither a proof of the builder's sort nor a proof that a threshold belongs to the database is needed.

\subsection{Fixed-Shape RPF Semantics}
\label{subsec:rpf_semantics}

We first pin down exactly what index a verifier expects. The snapshot holds \(N_0\) records \((\pi_i,x_i)\) with unique payloads \(\pi_i\ne\pi_\bot\) and encoded vectors \(x_i\in\mathbb F^D\); \(\pi_\bot\) is a reserved dummy payload used for padding. The snapshot description fixes the vector encoding, the integer ranges, the chunk width \(w_{\mathsf{ch}}\), and the \(n_{\mathsf{ch}}=\lceil N_0/w_{\mathsf{ch}}\rceil\) chunk commitments. The forest has \(L\) trees of depth \(H\) with \(S\ge\lceil N_0/2^H\rceil\) slots per leaf, and \(H\le\lfloor\log_2N_0\rfloor\) so that every internal node has records to split. Scores and squared distances are computed over range-constrained integers, and the public bounds must rule out field wraparound. Table~\ref{tab:notation} lists the parameters.

\begin{table}[tb]
\centering\small
\caption{Principal workload parameters. Capacity counts include padding; record counts do not.}
\label{tab:notation}
\begin{tabular}{@{}lp{0.70\columnwidth}@{}}
\toprule
Symbol & Meaning\\
\midrule
\(N_0,\ N\) & Raw records; padded capacity per tree \(N=2^H S\)\\
\(D,\ d\) & Raw dimension; optional reduced routing dimension\\
\(L,\ H,\ S\) & Trees, depth, and slots per leaf bucket\\
\(C=LS\) & Candidate slots per query before deduplication\\
\(w_{\mathsf{ch}}\) & Records allocated to a raw-chunk task\\
\(B,\ W,\ T\) & Tasks per proof, workers, and total thread budget\\
\bottomrule
\end{tabular}
\end{table}

\noindent\textbf{Balanced splits.} For tree \(\tau\) and internal node \(u\), the accepted setup fixes a vector \(a_{\tau,u}\) through its digest \(A_{\tau,u}\). Let \(I_{\tau,u}\) be the records reaching that node. The builder orders their keys
\[
  \kappa_{\tau,u}(\pi_i,x_i)=(\langle a_{\tau,u},x_i\rangle,\pi_i)
\]
lexicographically. Let \(\kappa_{(0)}<\cdots<\kappa_{(m-1)}\) be this strict order and \(r=\lfloor m/2\rfloor\). A valid boundary \(t_{\tau,u}=(\theta_{\tau,u},p_{\tau,u})\) satisfies
\[
  \kappa_{(r-1)}<t_{\tau,u}\le\kappa_{(r)}.
\]
Keys below the boundary go left and the others go right, so the lower \(r\) records form the left child no matter which boundary in the gap is chosen. Algorithm~\ref{alg:adapted_rpf_construction} picks \(\kappa_{(r)}\), but the verification relation accepts any separating boundary with the prescribed counts.

\begin{algorithm}[t]
\small
\caption{Fixed-shape RPF materialization}
\label{alg:adapted_rpf_construction}
\begin{algorithmic}[1]
\REQUIRE records \(\mathcal R\); \(L,H,S\); accepted vectors \(a_{\tau,u}\)
\ENSURE thresholds \(t_{\tau,u}\) and padded buckets \(\mathcal Y_{\tau,\lambda}\)
\FOR{each tree \(\tau\)}
  \STATE \(I_{\tau,\epsilon}\gets\mathcal R\)
  \FOR{depth \(h=0,\ldots,H-1\)}
    \FOR{each node \(u\) at depth \(h\)}
      \STATE sort \(I_{\tau,u}\) by \((\langle a_{\tau,u},x\rangle,\pi)\)
      \STATE \(m\gets |I_{\tau,u}|\); \(r\gets\lfloor m/2\rfloor\)
      \STATE \(t_{\tau,u}\gets\kappa_{(r)}\)
      \STATE \(I_{\tau,u0}\gets\) records at ranks \(0,\ldots,r-1\)
      \STATE \(I_{\tau,u1}\gets\) records at ranks \(r,\ldots,m-1\)
    \ENDFOR
  \ENDFOR
  \FOR{each leaf \(\lambda\)}
    \STATE \(\mathcal Y_{\tau,\lambda}\gets I_{\tau,\lambda}\) padded to \(S\) slots
  \ENDFOR
\ENDFOR
\end{algorithmic}
\end{algorithm}

Each bucket slot is \(Y_{\tau,\lambda,j}=(v,\pi,x)\) with a validity bit \(v\); an invalid slot is the canonical \((0,\pi_\bot,0)\). Because every split takes \(\lfloor m/2\rfloor\) records left, the verifier can compute each leaf's expected count \(c_{\tau,\lambda}\) from \(N_0\) alone. Bucket membership is thus fully prescribed, while the order of slots inside a bucket is free and does not affect queries.

\noindent\textbf{Query semantics.}
A query carries no payload, so it routes by score alone: at each node it goes left if \(\langle a_{\tau,u},q\rangle<\theta_{\tau,u}\) and right otherwise. Each tree contributes the \(S\) slots of one bucket. A valid candidate gets the squared distance \(\Delta(q,x)=\sum_r(q_r-x_r)^2\) in the original space, and padding gets a public \(\Delta_{\mathsf{pad}}\) larger than every valid distance. The \(C=LS\) candidates are then deduplicated by payload and sorted by distance, with dummies filling the tail; equal-distance candidates may appear in either order.

Construction and query use different keys on purpose. In Figure~\ref{fig:prelim-rpf-tiebreak}, payloads split equal-score records between the children, but a query with score 3 goes right. Two valid boundaries can give the same construction partition and still route a later query differently, so query correctness is defined relative to the \emph{committed} thresholds, not to some canonical median.

\subsection{Binding the Snapshot and Index}
\label{subsec:snapshot_commitment}

A construction certificate must connect two layouts that are organized independently: raw chunks on the input side and routed buckets on the index side. The authority publishes one salted hash \(C_b\) per raw chunk before any audit challenge is sampled, and P1 ties its record summary to this digest without per-record authentication paths. The index side commits to routing parameters and padded bucket contents:
\[
\begin{aligned}
 \mathsf{PH}_{\tau,u}&=\mathsf H(A_{\tau,u},\theta_{\tau,u},p_{\tau,u}),\\
 h_{\tau,\lambda,j}&=\mathsf H(v_j,\pi_j,\mathsf H(x_j)),\\
 \mathsf{BH}_{\tau,\lambda}&=\mathsf H(h_{\tau,\lambda,0},\ldots,h_{\tau,\lambda,S-1}).
\end{aligned}
\]
A route-tree node hashes its parameter digest with its children's hashes, and a leaf hashes its path bits. A separate binary Merkle tree places the bucket hashes at the same leaf addresses. The two trees give roots \(R_{\mathsf{rt},\tau}\) and \(R_{\mathsf{bk},\tau}\), and the index commitment \(C_{\mathsf{idx}}\) binds all roots, the snapshot identifier, and the public parameters. The design keeps construction cheap: P2 hashes its bucket directly instead of verifying per-record Merkle paths, while queries authenticate only visited buckets.

\noindent\phantomsection\textbf{Projection setup.}
\label{subsec:projection_setup}
The circuits take accepted digests \(A_{\tau,u}=\mathsf H(a_{\tau,u})\) as the projection boundary and check only that each routing vector matches its digest. Any public-randomness source that the provider cannot bias alone---such as a randomness beacon~\cite{rabin1983transaction} or distributed randomness protocol~\cite{syta2017scalable}---can expand a short public seed via an agreed PRG into the node vectors and digests (optionally with a separate setup proof); we treat this as an existing building block outside our proof scope. \sysname{}'s contribution is the other half: once directions are accepted, the construction relation fixes which records land in each bucket.

\subsection{Construction Audit}
\label{subsec:construction_relations}

\noindent\textbf{A common record summary.}
After the raw-chunk commitments \(\{C_b\}\), the accepted projection setup \(\mathsf T_{\mathsf{proj}}\), and the index commitment \(C_{\mathsf{idx}}\) (together with \(C_{\mathsf{map}}\) when reduced-dimensional routing is enabled) are fixed, the audit challenges \(\alpha\in\mathbb F\) and \(\beta\in\mathbb F^D\) are derived deterministically from this public transcript via Fiat--Shamir hashing so that any verifier can recompute them independently. Define
\[
 \Phi_{\alpha,\beta}(\pi,x)=1-\alpha\pi-\langle\beta,x\rangle .
\]
The product of these factors over a set of records is an order-independent summary of that multiset. Two different multisets of the same size give different polynomials in \((\alpha,\beta)\), so their summaries agree at random challenges only with the usual polynomial-identity-testing error. The payload term separates identical vectors, and a dummy slot contributes the multiplicative identity factor~1.

\noindent\textbf{P1: raw chunks.}
For chunk \(b\), let \(M_b\) encode a domain tag, snapshot identifier, chunk identifier, actual record count, and dimension. The authority chooses a private four-field salt \(\sigma_b\) and publishes the chunk digest
\[
 C_b=\mathsf H\bigl(M_b,\sigma_b,(\pi_i,x_i)_{i\in b}\bigr).
\]
Records are encoded in chunk order, each payload followed by its coordinates. P1 recomputes this hash and the following product from the same witness:
\[
  P_b=\prod_{i=bw_{\mathsf{ch}}}^{\min((b+1)w_{\mathsf{ch}},N_0)-1}
           \Phi_{\alpha,\beta}(\pi_i,x_i).
\]
The public inputs are \(\alpha,\beta,P_b,C_b\) and the snapshot and chunk identifiers, count, and dimension; records and salt stay private. The verifier matches these inputs to its accepted snapshot and challenges, so a prover cannot substitute a digest of its own choosing, even one that verifies. Hashing uses Poseidon. Hashing and the product both take \(O(w_{\mathsf{ch}}D)\) work, once per chunk and shared by all trees; a final partial chunk covers only its real records.

\noindent\textbf{P2: individual buckets.}
A bucket task is identified by \((\tau,\lambda)\); its witness is the \(S\) slots and the routing parameters along that leaf's path. The circuit makes four connected checks:

\begin{itemize}
\item \emph{Parameters:} hash each routing vector and its full threshold key, exposing \(A_{\tau,u}\) and \(\mathsf{PH}_{\tau,u}\) for public consistency checks.
\item \emph{Shape:} constrain validity bits, canonical dummy records, and exclusion of the dummy ID from valid slots; expose the valid record count \(\sum_j v_j\).
\item \emph{Placement:} enforce the strict lexicographic predicate for every valid record at every node on the path.
\item \emph{Binding:} use those same slot witnesses for \(\mathsf{BH}_{\tau,\lambda}\) and \(P_{\tau,\lambda}=\prod_j(1-v_j+v_j\Phi_{\alpha,\beta}(\pi_j,x_j))\).
\end{itemize}

Outside the circuit, the verifier compares the exposed projection digests with the accepted setup and the valid count with \(c_{\tau,\lambda}\). For a record with score \(s\), the right-side predicate is \((s>\theta)\lor(s=\theta\land\pi\ge p)\) and the left-side predicate is its complement. The circuit computes the comparison and equality bits, selects the predicate that the path bit requires, and gates a failure by \(v\). Padding therefore faces no routing requirement, whereas a valid record with a tied score cannot pick its side independently of its payload. No witness for the threshold record is needed.

\noindent\textbf{Assembling the certificate.}
The verifier requires every designated raw chunk and all \(L2^H\) distinct bucket positions to be covered, so repeated labels cannot stand in for missing tasks. It checks the common challenges, expected counts, shared node hashes, and consistency with the published index roots. For every tree \(\tau\) it then checks that the bucket summaries multiply to the raw summary:
\[
 \prod_{\lambda=0}^{2^H-1}P_{\tau,\lambda}
       =\prod_{b=0}^{n_{\mathsf{ch}}-1}P_b .
\]

\noindent\textbf{Why the checks suffice.}
Assume binding commitments and accepting proofs. \emph{Preservation:} for a fixed tree, the product equality identifies the tree's valid-record multiset with the authenticated raw multiset, up to the fingerprint error. Raw payloads are unique, so every raw record occurs exactly once in the tree. \emph{Placement:} complete task coverage and shared node hashes mean that these records are checked against one common set of path predicates. At the root, the descendant counts put exactly \(r=\lfloor N_0/2\rfloor\) records on the left; their keys all lie below the common boundary and all right-side keys lie at or above it. Since each raw record occurs once and keys are strictly ordered, the left set must be the \(r\) lowest keys, wherever the boundary falls in its gap. Repeating the argument in each child fixes the rank partition down to every leaf. Committed boundary values and in-leaf slot order remain free.

The work thus divides as follows. P1 supplies the reference records once, P2 establishes placement and local counts, and public checks tie identities and products together. No task needs the sorting trace of the whole forest. Chunk width and batch shape set each circuit's size, and the snapshot and forest layout set the task count. This bounds per-task resources, but total construction work remains, as Section~\ref{sec:experiments} measures.

\noindent\textbf{Example: local placement and global coverage.}
Consider four records \(r_i=(i,x_i)\) with \(x_1=(1,2)\), \(x_2=(2,1)\), \(x_3=(3,1)\), \(x_4=(0,4)\), raw chunks \((r_1,r_3)\) and \((r_2,r_4)\), and \(L=2,H=1,S=2\). Tree 0 uses \(a_0=(1,1)\) and boundary \((4,0)\), giving leaves \((r_1,r_2)\) and \((r_3,r_4)\); Tree 1 uses \(a_1=(1,-1)\) and boundary \((0,0)\), giving \((r_4,r_1)\) and \((r_2,r_3)\). Writing \(f_i=\Phi_{\alpha,\beta}(i,x_i)\), both trees reproduce the same raw product from different local partitions:
\[
\begin{aligned}
  P_0 P_1 &= (f_1 f_3)(f_2 f_4) = f_1 f_2 f_3 f_4 \\
  &= P_{0,0} P_{0,1} = (f_1 f_2)(f_3 f_4)
   = P_{1,0} P_{1,1} = (f_4 f_1)(f_2 f_3).
\end{aligned}
\]
Suppose the provider replaces tree 0's right leaf by \((r_3,r_3)\): its slots still pass path and count checks, but the tree product becomes \(f_1f_2f_3^2\), which differs from the raw product except in a fingerprint collision. Swapping the two correct leaves preserves the product but fails placement. For \(q=(1,2)\), the two trees select \((r_1,r_2)\) and \((r_4,r_1)\). P4 certifies the public list \((1,2,4,\pi_\bot)\) by checking that it covers exactly the distinct real candidates and that their private squared distances \(0,2,5\) are in nondecreasing order.

\subsection{Query Audit}
\label{subsec:query_relations}

\noindent\textbf{P3: route and candidates.}
P3 ties a public query \(q\) to one tree's selected bucket and to a candidate digest \(G_\tau\). Its witness holds the route bits, the node parameters \((a,\theta,p)\), authentication paths, and the bucket records. The circuit rebuilds both roots, which the verifier compares with the accepted index, and uses the route bits to select children and to enforce the scalar query rule: a score below \(\theta\) goes left, a score at least \(\theta\) goes right. Routing does not compare payloads, but the route hash still includes \(p\) so that parameters keep the identity fixed at construction. The authenticated slots then give bounded squared distances \(\Delta_{\tau,j}\) and item keys
\[
 g_{\tau,j}=\mathsf H(\pi_{\tau,j},\Delta_{\tau,j}),\qquad
 G_\tau=\mathsf H(g_{\tau,0},\ldots,g_{\tau,S-1}).
\]
Invalid slots yield the canonical key \(K_\bot=\mathsf H(\pi_\bot,\Delta_{\mathsf{pad}})\). P3 passes the public candidate digests \(G_\tau\) to P4 while keeping the record vectors, path bits, and distances private.

\noindent\textbf{P4: merge and rerank.}
The input of P4 is the concatenation of the \(L\) candidate lists, i.e., a length-\(C\) sequence of pairs \((\pi,\Delta)\) in which padding appears as \((\pi_\bot,\Delta_{\mathsf{pad}})\). Its output is a public payload sequence \(\mathsf{Out}\) of length \(C\): a prefix of distinct real payloads, then only \(\pi_\bot\). The verifier checks this shape directly, since \(\mathsf{Out}\) is public. The circuit must still prove two things about the hidden distances:
\begin{enumerate}
\item \emph{Same pairs.} The pairs \((\mathsf{Out}_r,\Delta'_r)\) with real payloads are exactly the distinct real pairs of the input, for a hidden distance array \(\Delta'\).
\item \emph{Sorted.} \(\Delta'_0\le\Delta'_1\le\cdots\le\Delta'_{C-1}\), with \(\Delta'_r=\Delta_{\mathsf{pad}}\) on dummy outputs and \(\Delta'_r<\Delta_{\mathsf{pad}}\) on real ones.
\end{enumerate}
Write \(g'_r=\mathsf H(\mathsf{Out}_r,\Delta'_r)\) for the output keys and \(g_i\) for the input keys opened from the digests \(G_\tau\). Since a record can be selected by several trees, input keys can repeat while the output is deduplicated, so multiset equality between \(\{g_i\}\) and \(\{g'_r\}\) would be wrong. What we need is equality of \emph{supports}: every non-dummy key on either side occurs on the other side, regardless of multiplicity. Because payloads are unique and \(\Delta\) is a function of the payload and the query, equal supports make the output the distinct input pairs.

\noindent\textbf{Support-inclusion gadget.}
We implement one direction of this check, from an array \(X\) to an array \(Y\) of equal padded length, and apply it twice, to \((X,Y)\) and to \((Y,X)\). The prover supplies permutations \(X''\) of \(X\) and \(Y''\) of \(Y\) such that equal values are adjacent in \(X''\) and the first element of each non-dummy group is aligned with an equal element of \(Y''\). The circuit checks
\[
\begin{aligned}
 (X''_0-K_\bot)(X''_0-Y''_0)&=0,\\
 (X''_i-K_\bot)(X''_i-X''_{i-1})(X''_i-Y''_i)&=0
 \quad(i>0).
\end{aligned}
\]
Each factor guards one case: an entry is a dummy (exempt), a repeat of the previous entry (it reuses that group's match), or equal to its aligned entry of \(Y''\). The first occurrence of every non-dummy value must therefore match some entry of \(Y\). For example, \(X=(a,b,a)\) and \(Y=(a,b,K_\bot)\) have the same real support. The forward witness \(X''=(a,a,b)\), \(Y''=(a,K_\bot,b)\) matches both block starts, and the repeated \(a\) needs no second copy in \(Y\). The reverse direction exempts the dummy. Thus an output may gain padding after deduplication even when the inputs held none.

\noindent\textbf{Fixing the auxiliary arrays before the challenge.}
Each claimed permutation is checked at a random field point \(\rho\), e.g., \(\prod_i(\rho-X_i)=\prod_i(\rho-X''_i)\), so the provider must commit to the four permutation arrays \(\mathcal A\) before it learns \(\rho\). \sysname uses one salted commitment,
\[
 C_{\mathsf{aux}}=\mathsf H(\mathsf{tag}_{a},C,\sigma,\Delta',\mathcal A),
\]
where \(\sigma\) is private randomness. Including \(\Delta'\) fixes the output keys too; the input keys are already bound by the accepted \(G_\tau\). The challenge is derived from the public transcript,
\[
 \rho=\mathsf H(\mathsf{tag}_{\rho},\mathsf{ctx},L,C,\pi_\bot,\Delta_{\mathsf{pad}},G_0,\ldots,G_{L-1},\mathsf{Out},C_{\mathsf{aux}}),
\]
where \(\mathsf{ctx}\) names the accepted index and query. The circuit recomputes \(C_{\mathsf{aux}}\) from the arrays it uses, and the verifier recomputes \(\rho\) from the public inputs, so a proof with a freely chosen challenge is rejected. This adds hashing work linear in \(C\) and leaves the circuit shape fixed. The client reads the first \(k\) real payloads of the certified order as the top-\(k\) answer.

\subsection{Workload and Proof Serving}
\label{subsec:proof_serving}

The relations above translate into the task counts of Table~\ref{tab:task_work}. Construction tasks scale with the size of the materialized index, and query tasks with the visited paths and the candidate budget. We separate index parameters (fixing logical workload) from serving parameters (controlling packaging and scheduling).

\begin{table}[tb]
\centering\small
\caption{Core task counts and arithmetic work for raw routing. Work describes vector coordinates or merge items, excluding hashing, proof-system overhead, and certificate integration. \(C=LS\).}
\label{tab:task_work}
\setlength{\tabcolsep}{3pt}
\begin{tabular}{@{}llll@{}}
\toprule
Task & Count & Records / task & Work / task\\
\midrule
P1: raw chunk & \(\lceil N_0/w_{\mathsf{ch}}\rceil\) & \(\le w_{\mathsf{ch}}\) & \(O(w_{\mathsf{ch}}D)\)\\
P2: bucket & \(L2^H\) & \(S\) slots & \(O(SHD)\)\\
P3: tree query & \(L\) & \(S\) slots & \(O((H+S)D)\)\\
P4: merge & \(1\) & \(C\) items & \(O(C)\)\\
\bottomrule
\end{tabular}
\end{table}

The counts fix integer encodings and comparison widths. They show which workload grows with each parameter and do not predict latency, since hashing, range checks, and circuit padding add cost; Section~\ref{sec:experiments} measures these costs.

\noindent\textbf{Index shape at a fixed candidate budget.}
Let \(N=2^H S\) be the padded capacity per tree and \(C=LS\) the candidate-slot budget. Substituting \(S=C/L\) into the bucket count gives
\[
 J_{\mathsf{bucket}}=L2^H=\frac{LN}{S}=\frac{L^2N}{C}.
\]
At fixed \(N\) and \(C\), more trees give smaller buckets but quadratically more bucket tasks. For \(N=2^{20}\) and \(C=8192\), going from \(L=8\) to \(L=64\) changes \(S\) from 1024 to 128 and \(H\) from 10 to 13, and multiplies the bucket tasks by 64. Each task is cheaper, so 64 is a task-count ratio, not a proving-time ratio. Construction costs \(O(LNHD)\) coordinates, while a query costs \(O(LHD+CD)\) for routing and distances. Fixing \(C\) fixes distance work, while construction and routing still depend on forest shape.

\noindent\textbf{Reusable contexts, batches, and workers.}
P2 and P3 repeat across many tasks, so the server compiles a circuit once for a fixed shape, such as \(B\) buckets with parameters \((B,S,D,H)\), and keeps its circuit data. Later requests only supply fresh witnesses. Circuit synthesis and build are startup costs; witness preparation, proving, verification, and serialization recur with every request.

Two mechanisms change the packaging. \emph{Batching} places \(B\) independent tasks in one circuit with one proof, so \(J\) tasks need \(J/B\) proofs. If a batch takes \(t_B\) to prove and occupies \(s_B\) bytes, its per-task costs are \(t_B/B\) and \(s_B/B\), and batching helps a metric only when this falls below the \(B=1\) value. The batch must also fit in memory. Verification time and proof size can shrink even when per-task proving time grows, so throughput alone cannot choose \(B\). \emph{Parallel serving} gives each of \(W\) workers its own reusable context and \(T/W\) of a fixed thread budget \(T\), trading parallelism within a request for concurrent requests; replicated contexts also cost memory. Section~\ref{sec:experiments} varies \(B\) at \(W=1\) and \(W\) at \(B=1\), so the effects of granularity and scheduling can be separated.

\noindent\textbf{Assembly and reuse.}
Proofs may arrive in any order, but the verifier places each at its logical position (a chunk index or a bucket address \((\tau,\lambda)\)) before multiplying summaries or rebuilding roots. Arrival order, worker identity, and batch boundaries do not change the statement, and a retried task takes the place of the failed one. Two kinds of reuse follow. Compiled circuit data depend only on a relation's shape and serve any witness of that shape. A construction certificate depends on a particular snapshot and index commitment and serves many queries against that version; changing records or setup requires a new certificate even when the circuit shape remains unchanged.

\subsection{Reduced-Dimensional Routing}
\label{subsec:reduced_routing_extension}

The PCA extension separates routing features from the original distance space. Let the accepted public model be \(\mathcal M=(U,\mu,\mathsf{enc})\), where \(U\in\mathbb F^{d\times D}\), \(\mu\in\mathbb F^D\), and \(\mathsf{enc}\) fixes the numerical interpretation. The implemented transform is the encoded centered map
\begin{equation}
z_i=U(x_i-\mu),\qquad z_q=U(q-\mu).
\label{eq:pca_map}
\end{equation}
The encoding retains integer numerators without in-circuit division or rounding. The authority fixes the model commitment
\[
C_{\mathsf{map}}=\mathsf H(\mathsf{tag},\mathsf{enc},D,d,\mu,U).
\]
The accepted index description binds this digest to its raw snapshot and roots. Application of the fixed map is certified; PCA training and the choice of its dimension are not.

\noindent\textbf{P1: folding the public linear map into the record summary.}
The raw commitment \(C_b\) covers only \((\pi_i,x_i)\), while P2 binds \((\pi_j,x_j,z_j)\) before the Fiat--Shamir challenges \((\alpha,\beta_x,\beta_z)\) are derived and evaluates
\[
\Phi_{\alpha,\beta_x,\beta_z}(\pi,x,z)
 =1-\alpha\pi-\langle\beta_x,x\rangle-\langle\beta_z,z\rangle.
\]
Naively expanding \(z_i=U(x_i-\mu)\) inside P1 costs \(O(w_{\mathsf{ch}}Dd)\) arithmetic plus hashing \(C_{\mathsf{map}}\). Because \(U,\mu\) are public and Equation~\eqref{eq:pca_map} is an exact field-linear map without rounding, substituting \(z_i=U(x_i-\mu)\) yields
\[
\Phi_{\alpha,\beta_x,\beta_z}(\pi,x,U(x-\mu))
 =c-\alpha\pi-\langle\widehat{\beta},x\rangle,
\]
with \(\widehat{\beta}=\beta_x+U^\top\beta_z\) and \(c=1+\langle\beta_z,U\mu\rangle\). The verifier computes \((\widehat{\beta},c)\) once per construction transcript outside the circuit in \(O(Dd)\) field operations from the public \((U,\mu)\) matching \(C_{\mathsf{map}}\) and supplies them as P1's public inputs. P1 then opens \(C_b\) on \((\pi_i,x_i)\) and evaluates \(\prod_i(c-\alpha\pi_i-\langle\widehat{\beta},x_i\rangle)\) in \(O(w_{\mathsf{ch}}D)\) work---matching raw P1 and reused across all trees. As a polynomial in \((\alpha,\beta_x,\beta_z)\), this folded product is identical to explicit in-circuit projection, certifying \(\{(\pi_j,x_j,z_j)\}=\{(\pi_i,x_i,U(x_i-\mu))\}\) with the same soundness and no authority preprocessing trust.

\noindent\textbf{P2: bind both spaces.}
Construction compares \((\langle a,z\rangle,\pi)\) with the committed threshold key. P2 evaluates the augmented factor \(\Phi_{\alpha,\beta_x,\beta_z}(\pi,x,z)\) on its slot witnesses and binds each slot as \(\mathsf H(v,\pi,\mathsf H(x),\mathsf H(z))\); invalid slots have both vectors zero. Binding \(z\) before the preservation challenge is essential even though distances later use \(x\). Complete coverage and the per-tree product equality then connect the routed features to those derived from the raw snapshot. Path arithmetic becomes \(O(SHd)\), while authentication and summaries still process the raw coordinates.

\noindent\textbf{P3: a publicly checked query transform.}
Since \(q\), \(U\), and \(\mu\) are public, the ordinary verifier computes \(z_q\) and checks the actual proof inputs against \((q,z_q,C_{\mathsf{map}})\) and the accepted roots. The P3 circuit contains neither \(U\) nor its multiplication by \(q\). It routes with \(z_q\), opens a bucket containing \(\mathsf H(x)\) and \(\mathsf H(z)\), and computes distances from \(q\) and \(x\). It need not recompute the candidates' features because construction has already bound them. P4 uses the same original-space distances and requires no new relation.

\noindent\textbf{Scope of folding.}
Folding requires a public, exact linear map over \(\mathbb F\); nonlinear/rounded extractors or private \(U\) require explicit in-circuit P1 projection (evaluated as an ablation in Section~\ref{subsec:exp_pca}) or authority-committed \((\pi,x,z)\). Model training and floating-point rounding remain outside the proof boundary.

\section{Experiments}
\label{sec:experiments}

Our evaluation answers four system questions. Sections~\ref{subsec:exp_utility}--\ref{subsec:exp_query} evaluate raw-vector routing over SIFT1M and GIST1M across plaintext serving, construction audit, and query audit (with PCA rows also recorded in Tables~\ref{tab:ann_v3}--\ref{tab:e2e_v4} for cross-reference), while Section~\ref{subsec:exp_pca} isolates reduced-dimensional PCA routing as a focused high-dimensional case study:
\begin{itemize}

\item \textbf{RQ1 (Plaintext fidelity):} Does \sysname{}'s circuit-friendly integer RPF match the retrieval quality of floating-point RPF while keeping plaintext query latency in the millisecond range?
\item \textbf{RQ2 (Construction audit):} How does decomposition make million-record construction feasible, and where do the costs go?
\item \textbf{RQ3 (Query audit):} Once an index is certified, how lightweight is auditing a challenged query?
\item \textbf{RQ4 (PCA case study):} On high-dimensional data, how much do PCA routing and linear-map folding improve recall and construction audit cost?
\end{itemize}

\subsection{Experimental Setup}
\label{subsec:experiment_method}

\noindent\textbf{Platform and retrieval workloads.}
All experiments run on a dual-socket AMD EPYC 9754 server (256 physical cores, 944~GiB RAM) over SIFT1M ($10^6$ base vectors, $D=128$, 10k queries) and GIST1M ($10^6$ base vectors, $D=960$, 1k queries). We evaluate four forest shapes at the same candidate budget $LS=8{,}192$: $(L,H,S)\in\{(8,10,1024),\allowbreak (16,11,512),\allowbreak (32,12,256),\allowbreak (64,13,128)\}$. Plaintext indexing and top-100 reranking follow Section~\ref{sec:circuit_design}'s exact integer rules, rescaling and rounding coordinates and routing coefficients so that dot products and squared Euclidean distances avoid field wraparound. Plaintext build time and single-query latency are timed on one CPU core with vectors in memory. For GIST PCA routing ($d=128$), a 128-component integer projection matrix is fit on the GIST learning split.

\noindent\textbf{Proof implementation and measurement.}
We implement P1--P4 in Rust with Plonky2~1.1.0~\cite{plonky2} and validate the complete pipeline on an eight-tree SIFT1M index: a separate verifier checks the full construction certificate and the first ten benchmark queries, whose certified top-100 ID lists are compared against plaintext search on the same index. Across our P1--P4 sweeps over chunk width, batch size, and bucket capacity at the endpoint shapes ($L\in\{8,64\}$), we report means over eight verified ZK proofs per setting using a single worker allocated 256 Rayon threads (Peak RSS includes circuit setup). To measure multi-worker concurrency at a fixed core budget, we split the same 256 Rayon threads equally across $W\in\{1,2,4,8\}$ workers over three matched 64-request trials ($B=1$, startup excluded).

\noindent\textbf{Cost aggregation.}
Alongside the full SIFT1M end-to-end run, Table~\ref{tab:e2e_v4} aggregates serial full-forest ($N=2^{20}$) and per-query costs across the remaining shapes by summing the measured single-worker per-proof means, excluding circuit startup, authority hashing, and certificate assembly.

\subsection{Plaintext Utility and Baseline Speed}
\label{subsec:exp_utility}

\begin{table}[tbp]
\centering\small
\setlength{\tabcolsep}{2.8pt}
\caption{Plaintext retrieval quality (Recall@100 / Hit@100, \%, where Hit@100 is the fraction of queries whose top-100 contains the true nearest neighbor) and single-core timing (Build s / Query ms) at fixed candidate budget $LS=8{,}192$ (five-seed means against original ground truth).}\label{tab:ann_v3}
\begin{tabular}{@{}llrrrr@{}}
\toprule
Workload & Metric & \shortstack{$L=8$\\$S=1024$} & \shortstack{$L=16$\\$S=512$} & \shortstack{$L=32$\\$S=256$} & \shortstack{$L=64$\\$S=128$} \\
\midrule
\multicolumn{6}{@{}l}{\emph{Floating-point references (Recall / Hit, \%)}}\\
SIFT & Recall / Hit & 34.9 / 58.2 & 43.1 / 69.4 & 51.5 / 79.2 & 59.7 / 86.6 \\
GIST & Recall / Hit & 12.2 / 22.7 & 15.0 / 27.7 & 18.1 / 33.0 & 21.4 / 39.6 \\
GIST rand-128 & Recall / Hit & 12.0 / 21.9 & 14.5 / 26.7 & 17.4 / 31.4 & 20.5 / 37.6 \\
GIST PCA-128 & Recall / Hit & 16.7 / 29.6 & 20.5 / 37.2 & 24.9 / 44.1 & 29.3 / 50.6 \\
\midrule
\multicolumn{6}{@{}l}{\emph{Integer \sysname (Recall / Hit, \%; Build s / Query ms)}}\\
SIFT & Recall / Hit & 34.8 / 57.9 & 43.1 / 69.2 & 51.6 / 79.0 & 59.7 / 86.6 \\
     & Build / Q    & 28 / 2.50   & 59 / 2.68   & 129 / 3.01  & 275 / 3.70  \\
GIST & Recall / Hit & 12.3 / 22.0 & 15.0 / 28.5 & 18.0 / 32.9 & 21.3 / 38.6 \\
     & Build / Q    & 91 / 8.84   & 199 / 7.76  & 417 / 8.18  & 872 / 9.28  \\
GIST PCA-128 & Recall / Hit & 17.0 / 30.6 & 20.8 / 37.0 & 24.9 / 42.8 & 29.4 / 51.4 \\
             & Build / Q    & 52 / 8.92   & 104 / 7.66  & 211 / 8.09  & 452 / 8.89  \\
\bottomrule
\end{tabular}
\end{table}

Table~\ref{tab:ann_v3} compares \sysname{}'s circuit-friendly integer RPF against floating-point RPF across four forest shapes at fixed candidate budget $LS=8{,}192$ (five-seed means). Growing the forest from 8 to 64 trees lifts integer recall@100 from 34.8\% to 59.7\% on SIFT and from 12.3\% to 21.3\% on GIST. Across all four shapes, integer and floating-point mean recall@100 stay within 0.32 percentage points of each other, showing that integerization introduces negligible loss while high-dimensional raw GIST benefits from the PCA routing studied in Section~\ref{subsec:exp_pca}.

On the plaintext path, building a million-vector index takes 0.5--14.5\,min on one core, while mean top-100 query latency stays under 10\,ms (2.5--3.7\,ms on SIFT; 7.8--9.3\,ms on GIST) because fixed-budget reranking dominates online work. This establishes the fast plaintext serving path that \sysname leaves untouched for ordinary, unchallenged queries.

\begin{answerbox}
\textup{\textbf{Answer to RQ1.}} Integer \sysname matches floating-point RPF recall@100 within $0.32$\,pp across all shapes, benefits from deeper forests, and serves unchallenged queries with sub-10\,ms mean latency on a single CPU core without proof overhead.
\end{answerbox}

\subsection{Construction Audit: P1 and P2}
\label{subsec:exp_construction}

\begin{table}[tb]
\caption{Representative per-proof costs for P1--P4 (means over eight verified proofs, one worker). P1 lists chunk width; P2 batches eight buckets at $S=1{,}024$; P3 proves one tree.}
\label{tab:per_proof_v4}
\centering\footnotesize
\setlength{\tabcolsep}{2.0pt}
\begin{tabular*}{\columnwidth}{@{\extracolsep{\fill}}llrrrrr@{}}
\toprule
\textbf{Rel.} & \textbf{Workload} & \shortstack{\textbf{Gates}\\($\times 10^3$)} & \shortstack{\textbf{Prove}\\(s)} & \shortstack{\textbf{Size}\\(KiB)} & \shortstack{\textbf{Verify}\\(ms)} & \shortstack{\textbf{RSS}\\(GiB)} \\
\midrule
P1 & SIFT raw (8K)         &   185.8 &  10.1 & 162.5 & 16.4 &  18.0 \\
P1 & GIST raw (8K)         & 1,378.5 & 102.3 & 192.1 & 19.3 & 101.8 \\
P1 & GIST PCA expl.\ (256)   & 1,645.4 &  90.4 & 194.4 & 29.3 & 102.7 \\
P1 & GIST PCA fold (8K)      & 1,378.5 & 98.7 & 193.3 & 18.6 & 99.6 \\
\midrule
P2 & SIFT raw (8 bkt)      & 1,010.9 &  48.3 & 182.2 & 19.8 &  52.7 \\
P2 & GIST raw (8 bkt)      & 5,960.6 & 503.9 & 215.6 & 30.1 & 363.7 \\
P2 & GIST PCA (8 bkt)      & 2,782.4 & 208.8 & 208.0 & 24.5 & 186.9 \\
\midrule
P3 & SIFT raw ($S=1{,}024$) &    33.5 &   3.1 & 147.6 & 13.9 &   4.4 \\
P3 & SIFT raw ($S=128$)      &     4.5 &   1.1 & 132.1 & 13.4 &   1.2 \\
P3 & GIST raw ($S=1{,}024$) &   226.6 &  11.3 & 170.7 & 18.7 &  16.2 \\
P3 & GIST raw ($S=128$)      &    30.4 &   3.1 & 154.0 & 15.0 &   4.4 \\
P3 & GIST PCA ($S=1{,}024$) &   225.1 &  11.5 & 173.1 & 43.2 &  16.1 \\
\midrule
P4 & Merge ($LS=8{,}192$)  &    53.3 &   3.0 & 208.9 & 17.7 &   5.1 \\
\bottomrule
\end{tabular*}
\end{table}

\begin{table}[tb]
\caption{Audit costs at $LS=8{,}192$ and $B=8$ for construction. The first row reports the full SIFT1M end-to-end run (mean over ten queries); remaining rows sum component means at $N=2^{20}$ ($L$ unbatched P3 proofs plus P4 per query).}
\label{tab:e2e_v4}
\centering\scriptsize
\setlength{\tabcolsep}{2.2pt}
\begin{tabular*}{\columnwidth}{@{\extracolsep{\fill}}lrrrrrr@{}}
\toprule
& \multicolumn{3}{c}{\textbf{Build audit (once/ver.)}} & \multicolumn{3}{c}{\textbf{Query audit (per query)}} \\
\cmidrule(lr){2-4}\cmidrule(lr){5-7}
\textbf{Workload} & \shortstack{\textbf{Prove}\\(h)} & \shortstack{\textbf{Cert.}\\(GiB)} & \shortstack{\textbf{Ver.}\\(min)} & \shortstack{\textbf{Prove}\\(s)} & \shortstack{\textbf{Cert.}\\(MiB)} & \shortstack{\textbf{Ver.}\\(s)} \\
\midrule
SIFT raw, $L=8$ (meas.) & 11.6 & 0.20 & 0.3 & 25.7 & 1.35 & 0.13 \\
\midrule
SIFT raw, $L=8$ (est.) & 14.1 & 0.20 & 0.4 & 27.8 & 1.36 & 0.13 \\
SIFT raw, $L=64$       & 177.3 & 10.37 & 18.2 &  76.0 & 8.46 & 0.87 \\
GIST raw, $L=8$        & 147.0 &  0.23 &  0.6 &  93.8 & 1.54 & 0.17 \\
GIST raw, $L=64$       & 875.0 & 11.72 & 22.0 & 202.5 & 9.83 & 0.98 \\
\midrule
GIST PCA expl., $L=8$   & 162.3 &  0.96 &  2.4 &  95.3 & 1.56 & 0.36 \\
GIST PCA expl., $L=64$  & 536.2 & 12.16 & 22.1 & 193.2 & 9.85 & 2.67 \\
GIST PCA fold, $L=8$   & 62.9 & 0.23 & 0.5 &  95.3 & 1.56 & 0.36 \\
GIST PCA fold, $L=64$  & 436.8 & 11.42 & 20.2 & 193.2 & 9.85 & 2.67 \\
\bottomrule
\end{tabular*}
\end{table}

\begin{figure}[tb]
\centering
\includegraphics[width=\columnwidth]{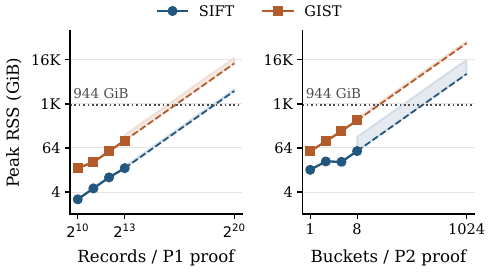}
\caption{Measured Peak RSS (solid) and linear extrapolations (dashed/shaded) versus 944\,GiB server RAM. P2's right endpoint covers a single tree, not a forest.}
\label{fig:memory_extrapolation}
\end{figure}

\noindent\phantomsection\textbf{Decomposition makes million-record audits fit in server RAM.}\label{subsec:memory_extrapolation}
Table~\ref{tab:per_proof_v4} summarizes the representative per-proof cost of each circuit. Every raw P1--P4 proof is compact (132--216\,KiB) and verifies in 13--30\,ms regardless of dimension, so the binding systems constraint is prover memory rather than verifier cost. Because Peak RSS scales nearly linearly with task size, extrapolating our measured operating points to a monolithic proof shows why naive proving fails (Figure~\ref{fig:memory_extrapolation}): authenticating $2^{20}$ GIST records in one P1 proof requires 13--18\,TiB, and proving a single depth-10 tree in one P2 proof requires 46--52\,TiB---more than an order of magnitude beyond our 944\,GiB server even before accounting for multiple trees. Chunking P1 and leaf-splitting P2 turn prover memory into a tunable knob, keeping Peak RSS within 18--364\,GiB in Table~\ref{tab:per_proof_v4} (and down to 52\,GiB for unbatched GIST P2).

\begin{figure}[tb]
\centering
\includegraphics[width=\columnwidth]{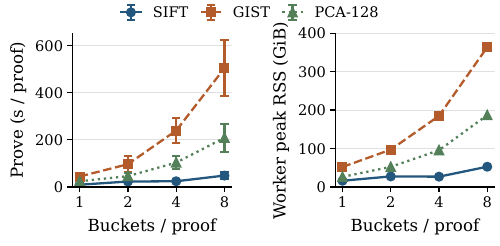}
\caption{P2 batching sweep ($S=1{,}024, H=10$): mean $\pm$ SD proving time over eight proofs and worker peak RSS. PCA-128 curves are analyzed in Section~\ref{subsec:exp_pca}.}
\label{fig:batch_scaling}
\end{figure}

\noindent\textbf{Batching compresses certificates; splitting fixed cores across workers boosts throughput.}
Within our RAM budget, batching and multi-worker concurrency serve distinct roles. Batching eight buckets per P2 proof is the primary lever for \emph{certificate footprint}: because each Plonky2 proof's size and verification time grow only modestly with circuit size, merging eight buckets cuts the proof count eightfold, reducing per-bucket proof bytes by 85--86\% and verification time by 81--85\% across workloads. Its effect on proving throughput and memory (Figure~\ref{fig:batch_scaling}) depends on power-of-two domain padding. On SIFT ($S=1{,}024$), $B=2$ and $B=4$ fit inside the same $2^{19}$-row domain, absorbing unused rows and reducing per-bucket proving time to $0.64\times$ at $B=8$. On GIST ($S=1{,}024$), increasing $B$ from 1 to 8 doubles the domain $M$ at each step from $2^{20}$ to $2^{23}$; across the four batch means, proving time fits $aM\log_2 M+b$ ($R^2=0.9993$), rising from 44.3 to 503.9\,s per proof (+42\% per bucket).

Concurrency addresses \emph{CPU utilization} instead. Because a single Plonky2 proof saturates well below 256 threads, dividing the same 256-thread budget across eight independent workers (32 threads each) accelerates P2 queues by $4.9$--$6.3\times$ with no extra cores (Figure~\ref{fig:parallel_scaling}, left). The trade-off is aggregate memory provisioning: on GIST ($S=1{,}024$), summed worker peak RSS grows from 58\,GiB at $W=1$ to 310\,GiB at $W=8$.

\noindent\textbf{Bucket proofs dominate, making build audits offline and reusable.}
In a full end-to-end run on SIFT1M ($L=8$), one worker proved the entire index in 11.64\,h---123 P1 proofs covering one million records and 1,024 batched P2 proofs ($B=8$) covering all 8,192 buckets---and a separate verifier checked the 0.20\,GiB certificate in 20.27\,s. This measured time is 17\% faster than Table~\ref{tab:e2e_v4}'s 14.1\,h sum of small-sample means, showing that the component sum is conservative on this full-scale workload.

For raw routing in Table~\ref{tab:e2e_v4}, shared P1 chunks account for under 3\% of eight-tree build work on both datasets; P2 bucket proofs dominate. At fixed $LS=8{,}192$, growing from 8 to 64 trees adds three levels per tree and increases the bucket count $64\times$ (from 8,192 to 524,288). Despite smaller buckets, total serial build work rises $12.6\times$ on SIFT (14.1 to 177.3\,h) and $6.0\times$ on GIST (147.0 to 875.0\,h), with 64-tree certificates reaching 10.4--11.7\,GiB (18--22\,min to verify). Because the certificate is published once per index version and reused by all verifiers without exposing raw vectors, its cost amortizes over the index's lifetime (e.g., 42\,ms per query for the measured SIFT1M index over $10^6$ queries), and independent proofs can be compressed via recursive aggregation at extra prover cost.

\begin{answerbox}
\textup{\textbf{Answer to RQ2.}} Decomposition turns infeasible tens-of-terabyte monolithic proofs into RAM-bounded tasks that also unlock multi-core utilization (splitting 256 fixed threads across 8 workers speeds P2 by $5$--$6\times$), while batching trims per-bucket certificate size by 85--86\%. Nevertheless, P2 bucket proofs still dominate total work, making full-forest auditing an offline, once-per-version investment reused across all verifiers and clients.
\end{answerbox}

\subsection{Query Audit: P3 and P4}
\label{subsec:exp_query}

\begin{figure}[tb]
\centering
\includegraphics[width=\columnwidth]{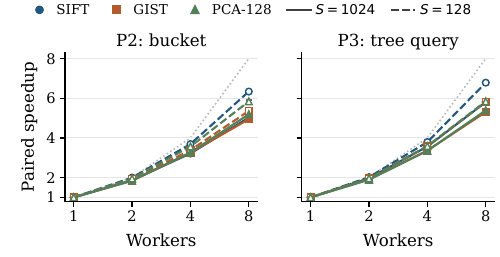}
\caption{Matched-work P2 and P3 worker scaling (64 requests, $B=1$, 256 total threads). Solid: $S=1{,}024$; dashed: $S=128$; gray: ideal scaling.}
\label{fig:parallel_scaling}
\end{figure}

Once a construction certificate is accepted, auditing a challenged query pays only for $L$ per-tree route/distance proofs (P3) plus one cross-tree merge (P4). Because P4 operates solely on the fixed budget of $C=LS=8{,}192$ candidate $(\pi,\Delta)$ pairs rather than raw vectors, it is invariant to vector dimension and forest shape, requiring 3.0\,s proving, 208.9\,KiB per proof, 17.7\,ms verification, and 5.1\,GiB peak RSS across all evaluated shapes (Table~\ref{tab:per_proof_v4}). Query audit cost therefore tracks the $L$ P3 proofs, taking 3.1--11.3\,s (4.4--16.2\,GiB) at $S=1{,}024$ and 1.1--3.1\,s (1.2--4.4\,GiB) at $S=128$.

On the certified eight-tree SIFT1M index, audited queries averaged 25.65\,s of proving and 0.13\,s verification, with all ten certificates passing and every top-100 ID list matching plaintext search in rank order. Across all raw-routing shapes in Table~\ref{tab:e2e_v4}, a query audit requires 28--76\,s of serial proving on SIFT and 94--203\,s on GIST, 1.4--9.8\,MiB of proofs, and under one second of verification (0.13--0.87\,s on SIFT; 0.17--0.98\,s on GIST)---three to four orders of magnitude lighter in proving time than construction. Moving from 8 to 64 trees raises serial query time because it requires eight times as many P3 invocations, yet both batching and concurrency mitigate this growth effectively: at $S=128$, P3 circuits are small enough that batching eight trees absorbs padding and cuts per-tree proving time to $0.34$--$0.46\times$, while splitting the same 256 threads across eight workers fits easily in RAM and speeds P3 queues by $5.3$--$6.8\times$ (Figure~\ref{fig:parallel_scaling}, right) before the 3\,s merge.

\begin{answerbox}
\textup{\textbf{Answer to RQ3.}} On the certified SIFT1M index, audited queries average 25.7\,s of serial proving and 0.13\,s verification; across all raw-routing shapes, query audits stay within 28--203\,s serial proving, 1.4--9.8\,MiB, and under one second of verification, with eight fixed-budget workers speeding P3 queues by 5.3--6.8$\times$.
\end{answerbox}

\subsection{Case Study: Reduced-Dimensional PCA Routing}
\label{subsec:exp_pca}

\noindent\textbf{PCA lifts recall and halves P2, without slowing query proving.}
On 960-dimensional GIST, projecting routing features to $d=128$ via integer PCA while keeping 960-dimensional reranking improves both utility and plaintext speed (Table~\ref{tab:ann_v3}): recall@100 rises from 12.3\% to 17.0\% at $L=8$ and from 21.3\% to 29.4\% at $L=64$ (in the floating-point reference, PCA-128 reaches 29.3\% vs.\ only 20.5\% for random-128, confirming that the gain comes from the learned PCA subspace), while Hit@100 climbs from 22.0\% to 30.6\% at $L=8$ and from 38.6\% to 51.4\% at $L=64$, and plaintext build time drops by nearly half (872 to 452\,s). Shorter routing vectors also cut batched P2 proving from 503.9 to 208.8\,s and peak RSS from 363.7 to 186.9\,GiB (Table~\ref{tab:per_proof_v4} and Figure~\ref{fig:batch_scaling}). On the query path (Table~\ref{tab:e2e_v4}, right), because the verifier checks the query projection $z_q=U(q-\mu)$ publicly while P3 still authenticates buckets and computes 960-dimensional distances, PCA leaves query proving time essentially unchanged (95.3 vs.\ 93.8\,s at $L=8$; 193.2 vs.\ 202.5\,s at $L=64$) and increases per-tree P3 verification modestly (43.2\,ms at $S=1{,}024$ in Table~\ref{tab:per_proof_v4}, including per-proof public model and query checks, giving 0.36--2.67\,s total query verification).

\begin{figure}[tb]
\centering
\includegraphics[width=\columnwidth]{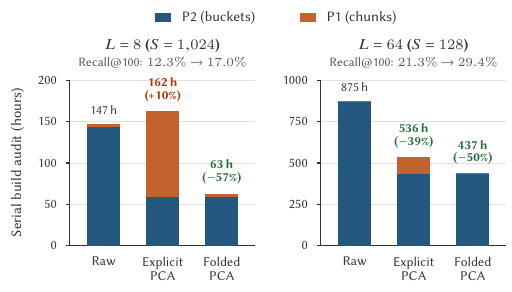}
\caption{GIST1M ($D=960 \rightarrow d=128$) full-forest construction audit breakdown into P1 (chunks) and P2 (buckets) at $N=2^{20}, B=8$. Bar labels give total serial hours and change relative to raw routing.}
\label{fig:pca_breakdown}
\end{figure}

\noindent\textbf{Linear-map folding eliminates the P1 projection bottleneck.}
Figure~\ref{fig:pca_breakdown} and Table~\ref{tab:e2e_v4} (left) compare explicit in-circuit projection against \sysname{}'s linear-map folding (Section~\ref{subsec:reduced_routing_extension}):
\begin{itemize}
\item \textbf{Explicit in-circuit PCA (ablation):} Expanding the dense $960\!\times\!128$ matrix multiply inside P1 consumes roughly 6.4k gates per record, with 102.7\,GiB peak RSS at the largest tested chunk of 256 records (Table~\ref{tab:per_proof_v4}), raising total P1 work from 3.6\,h (raw) to 102.9\,h. At $L=8$, this fixed P1 cost outweighs the P2 reduction and makes total build work 10\% \emph{higher} (162.3 vs.\ 147.0\,h). At $L=64$, however, P1 amortizes across 64 trees and cheaper buckets cut total build work by 39\% (536.2 vs.\ 875.0\,h).
\item \textbf{Folded linear PCA (\sysname):} Folding $U^\top\beta_z$ into $\widehat{\beta}$ removes the matrix multiply from P1 with no extra authority trust. P1 returns to 8,192-record chunks with the exact same gate count as raw P1 (1,378.5k gates, 98.7\,s, and 99.6\,GiB peak RSS per proof in Table~\ref{tab:per_proof_v4}), lowering total P1 work $29\times$ to 3.5\,h and total GIST build work by 57\% at $L=8$ (62.9\,h) and 50\% at $L=64$ (436.8\,h). Restoring 8,192-record chunks also cuts P1 proof count $32\times$ (4,096 to 128 at $N=2^{20}$), shrinking the $L=8$ certificate from 0.96 to 0.23\,GiB (2.4 to 0.5\,min to verify), matching raw routing's size.
\end{itemize}

\begin{answerbox}
\textup{\textbf{Answer to RQ4.}} PCA-128 lifts GIST recall (+8.1\,pp at $L=64$) and halves P2 cost without slowing query proving. Folding the public linear map cuts P1 work $29\times$ over explicit in-circuit projection (102.9 to 3.5\,h) with no extra trust, reducing total GIST build work over raw routing by 57\% ($L=8$) and 50\% ($L=64$).
\end{answerbox}

\FloatBarrier
\section{Conclusion}
\label{sec:conclusion}

We presented \sysname, a system that enables clients to verify that a vector index was constructed faithfully from a committed raw database without accessing private vectors or rebuilding the index. By organizing an RPF into fixed-capacity leaf buckets and checking local placement, balanced counts, and whole-snapshot record preservation, \sysname certifies construction without proving step-by-step sorting and reuses the resulting construction certificate for audit-on-demand query proofs. Ordinary queries run with zero proof overhead at sub-10\,ms latency, while challenged queries reuse the certificate for sub-second verification on raw workloads. Our Plonky2 prototype verifies million-vector construction and queried top-$k$ answers end-to-end within server RAM, scales parallel proving under a fixed thread budget, and eliminates in-circuit PCA projection overhead via linear-map folding---verifying an eight-tree SIFT1M certificate in 20.27\,s, audited queries in 0.13\,s, and cutting GIST build work by 50--57\%.

\sysname takes the released raw snapshot as authoritative and leaves projection randomness and PCA training to setup; linear-map folding likewise requires a public, exact linear map, whereas private or nonlinear extractors stay outside folding. Because independent chunk and bucket tasks parallelize across machines while total offline work grows with forest size, \sysname best fits long-lived snapshots where many queries amortize one certificate. Looking ahead, accelerating per-tree proving, compressing certificates via recursive aggregation, supporting incremental updates without re-certification, and extending audit-by-final-partition to other ANN indexes remain key open challenges.

\bibliographystyle{ACM-Reference-Format}
\bibliography{paper}
\end{document}